\pdfoutput=1

\documentclass[reprint,aps,prx,twocolumn,floatfix,superscriptaddress,nofootinbib]{revtex4-2}
 
\usepackage[utf8]{inputenc}
\usepackage[T1]{fontenc}
\usepackage{lmodern}
\usepackage[english]{babel}

\usepackage{graphicx}
\usepackage{amsmath}
\usepackage{amssymb}
\usepackage{amsfonts}
\usepackage{mathtools}
\usepackage{bm}
\usepackage{bbm}
\usepackage{dsfont}
\usepackage{physics}
\usepackage{siunitx}

\usepackage{dcolumn}
\usepackage{booktabs}
\usepackage{multirow}
\usepackage{float}
\usepackage{algorithm}
\usepackage{algpseudocode}

\usepackage{enumitem}
\usepackage{lineno}
\usepackage{appendix}
\usepackage{multibib}
\usepackage{comment}
\usepackage[dvipsnames]{xcolor}
\usepackage{soul}

\usepackage{caption}
\DeclareCaptionLabelSeparator{bar}{.~|~}
\DeclareCaptionJustification{fulljust}{%
  \leftskip=0pt \rightskip=0pt \parfillskip=0pt plus 1fil \parindent=0pt}
\usepackage{hyperref}

\newcommand{\beginsupplement}{%
        \setcounter{table}{0}
        \renewcommand{\thetable}{S\arabic{table}}%
        \setcounter{figure}{0}
        \renewcommand{\thefigure}{S\arabic{figure}}%
        \setcounter{equation}{0}
        \renewcommand{\theequation}{S\arabic{equation}}%
     }

\begin{document}

\title{All-electrical quantum control of a silicon MOS qubit array via intrinsic spin--orbit coupling}

\author{Noah D. Johnson}
\email[Corresponding author: ]{ndjohn4@engineering.upenn.edu}
\affiliation{Department of Electrical and Systems Engineering, University of Pennsylvania, Philadelphia, Pennsylvania 19104, USA}
\author{Vatsal K. Bandaru}
\affiliation{Department of Electrical and Systems Engineering, University of Pennsylvania, Philadelphia, Pennsylvania 19104, USA}
\author{Seong Woo Oh}
\affiliation{Department of Electrical and Systems Engineering, University of Pennsylvania, Philadelphia, Pennsylvania 19104, USA}
\author{Shize Che}
\affiliation{Department of Computer and Information Science, University of Pennsylvania, Philadelphia, Pennsylvania 19104, USA}
\author{Mridul Pushp}
\affiliation{Department of Electrical and Systems Engineering, University of Pennsylvania, Philadelphia, Pennsylvania 19104, USA}
\author{Jonathan M. Hess}
\affiliation{Department of Physics, University of Pennsylvania, Philadelphia, Pennsylvania 19104, USA}
\author{Giovanni A. Oakes}
\affiliation{Quantum Motion, 9 Sterling Way, London, N7 9HJ, United Kingdom}
\author{David J. Ibberson}
\affiliation{Quantum Motion, 9 Sterling Way, London, N7 9HJ, United Kingdom}
\author{Keith Muir}
\affiliation{Quantum Motion, 9 Sterling Way, London, N7 9HJ, United Kingdom}
\author{April Carniol}
\affiliation{Quantum Motion, 9 Sterling Way, London, N7 9HJ, United Kingdom}
\author{Sofie Beyne}
\affiliation{imec, Kapeldreef 75, 3001 Leuven, Belgium}
\author{Yosuke Shimura}
\affiliation{imec, Kapeldreef 75, 3001 Leuven, Belgium}
\author{Danny Wan}
\affiliation{imec, Kapeldreef 75, 3001 Leuven, Belgium}
\author{Julien Jussot}
\affiliation{imec, Kapeldreef 75, 3001 Leuven, Belgium}
\author{Stefan Kubicek}
\affiliation{imec, Kapeldreef 75, 3001 Leuven, Belgium}
\author{Kristiaan De Greve}
\altaffiliation[Present address: ]{Google Quantum AI, Santa Barbara, CA, USA}
\affiliation{Department of Electrical Engineering (ESAT), KU Leuven, 3001 Leuven, Belgium}
\author{M. Fernando Gonzalez-Zalba}
\affiliation{Quantum Motion, 9 Sterling Way, London, N7 9HJ, United Kingdom}
\affiliation{CIC nanoGUNE BRTA, Donostia-San Sebastian, Gipuzkoa, Spain}
\affiliation{IKERBASQUE, Basque Foundation for Science, Bilbao, Spain}
\author{Ross C. C. Leon}
\affiliation{Quantum Motion, 9 Sterling Way, London, N7 9HJ, United Kingdom}
\author{John J. L. Morton}
\affiliation{Quantum Motion, 9 Sterling Way, London, N7 9HJ, United Kingdom}
\affiliation{University College London, Gower Street, London, WC1E 6BT, United Kingdom}
\author{Anthony J. Sigillito}
\email[Corresponding author: ]{asigilli@engineering.upenn.edu}
\affiliation{Department of Electrical and Systems Engineering, University of Pennsylvania, Philadelphia, Pennsylvania 19104, USA}
\affiliation{Department of Computer and Information Science, University of Pennsylvania, Philadelphia, Pennsylvania 19104, USA}
\affiliation{Quantum Motion, 5700 Rivertech Ct., Riverdale, MD, 20737, USA}


\begin{abstract}

Silicon spin qubits based on industrial metal--oxide--semiconductor (MOS) processes are promising for scalable quantum computing, but controlling their spins usually requires extra structures, such as microwave antennas or micromagnets, which complicate scaling. Here we show that the gates that already define the quantum dots can control the spins on their own, using only the weak intrinsic spin-orbit coupling at the silicon-oxide interface. We electrically drive all four qubits in an array fabricated on a 300-mm wafer line, reaching single-qubit gate fidelities of up to 99.53\%, comparable to antenna-driven gates on the same device. The number of electrons in each dot provides a post-fabrication tuning knob: at one site, filling the dot from one to five electrons increases the electrically driven Rabi frequency from 0.14 to \SI{1.03}{\mega\hertz} and the gate fidelity from 96.09\% to 99.50\%. Because no additional structures or control lines are required, the approach extends directly to the dense, multiqubit devices already being fabricated in foundries.
\end{abstract}

\maketitle

Silicon spin qubits meet the basic requirements for fault-tolerant quantum computing: high-fidelity initialization, readout, and control are routine, with recent single- and two-qubit gate fidelities exceeding the error correction threshold~\cite{Yoneda:2018, Xue:2022p343, Noiri:2022p338, Mills:2022p5130, Tanttu:2024, Wu:2026}. These device-level advances have recently been extended to system-level demonstrations, including physical qubit arrays with more than 50 quantum dots~\cite{HRL:2026}, quantum error detection and correction schemes~\cite{Takeda:2022, HRL:2026, Undseth:2026}, and coherent spin shuttling~\cite{De_Smet:2025, Matsumoto:2026, Beer:2026, Undseth:2026}. Spin qubits based on silicon MOS technology are of particular interest for industrial manufacturing~\cite{Gonzalez_Zalba:2021, Zwerver:2022p184, Neyens:2024p80, Steinacker:2025}: the gate stack shares its process steps with modern transistor manufacturing, devices from 300-mm lines show low charge noise~\cite{Elsayed:2024}, reproducible dot formation~\cite{Stuyck:2021, Camenzind:2021}, and planar geometries permit two-dimensional arrays of the kind needed for surface-code architectures~\cite{Veldhorst:2017, Gonzalez_Zalba:2021}. Recent work in such devices has established compact readout schemes that fit within a repeating unit cell~\cite{Laine:2026, Chittock-Wood:2026} and multi-qubit operations that are mediated through the exchange interaction~\cite{Veldhorst:2015, Watson:2018, Tanttu:2024, Steinacker:2025}.


To enable further scaling, along with readout and multi-qubit control, methods that simplify the single qubit control infrastructure are also necessary. Because electron spins couple to magnetic fields, single-qubit rotations in silicon have been conventionally driven by electron spin resonance (ESR) using an on-chip antenna or stripline~\cite{Koppens:2006p766, Pla:2012p489, Dehollain:2013, Veldhorst:2014}. However, an antenna requires an additional gate layer and creates a field on the scale of a wavelength, making addressability a challenge. A popular alternative is to drive the spin with electric fields, which can be tightly confined. In this scheme, the magnetic field gradient created by an on-chip micromagnet converts a gate-induced displacement of the electron into an effective oscillating magnetic field and enables electric-dipole spin resonance (EDSR) via an artificial spin--orbit coupling ~\cite{PioroLadriere:2008p776, Kawakami:2014, Yoneda:2018}. Micromagnet-enabled EDSR has produced the highest gate fidelities reported in silicon~\cite{Yoneda:2018, Xue:2022p343, Noiri:2022p338, Takeda:2026}, but can limit coherence and relaxation ~\cite{Borjans:2019}. More importantly, large field gradients induced by micromagnets will likely not be compatible with the scaled architectures necessary for the implementation of high-efficiency error correction codes ~\cite{O_Gorman:2016, Cai:2019, Siegel:2026}.

Electrons in silicon experience a finite, albeit weak, spin--orbit coupling (SOC). In Si-MOS devices it is interface-induced, since bulk silicon is centrosymmetric. Theory and measurements of the angular dependence of the $g$-factor have shown that it is dominated by a Dresselhaus-like term arising from interface inversion asymmetry, with a smaller Rashba contribution from the vertical confinement field ~\cite{Jock:2018, Tanttu:2019, Ruskov:2018p245424, Ferdous:2018p26, Chittock-Wood:2026}. Because it originates at the Si/SiO$_2$ boundary, its strength depends on atomic-scale details such as interface steps, local strain, and the proximity of low-lying valley states, all of which vary from device to device and dot to dot~\cite{Culcer:2010p205315, Ferdous:2018p26, Cifuentes:2024}. As a result, the strength of intrinsic EDSR at a given site cannot be predicted in advance. However, intrinsic SOC has been used to drive spins electrically in singlet-triplet Si-MOS double dots~\cite{Jock:2018} and SOI nanowire dots~\cite{Bourdet:2018}. Individual Si-MOS dots tuned to an orbital-degeneracy point can provide fast EDSR ``on--demand''~\cite{Gilbert:2023}, but such points require precise electrostatic tuning that is difficult to reproduce across many qubits. 

Intrinsic SOC is thus a viable mechanism for all-electrical control, but 
realizing it across an array requires a strategy that 
tolerates the unavoidable site-to-site variability in spin--orbit 
strength and qubit frequency~\cite{Cifuentes:2024, Chittock-Wood:2026}. 
Varying electron occupancy is one such strategy, largely unexplored beyond two-qubit demonstrations~\cite{Leon:2021}. Set entirely by static gate voltages after fabrication, it requires 
no process modification and can be tuned independently at each 
site~\cite{Volk:2019p29}. At odd occupancies with a single valence electron, each dot behaves as a spin-1/2 qubit~\cite{Hu:2001, Leon:2020p797}, where disorder determines whether its internal level structure is better described by shell filling or by a Wigner-molecule picture with strong electron--electron interactions~\cite{Corrigan:2021p127701,Ercan:2021p235302, Abadillo-Uriel:2021}. At higher filling, extended valence orbitals 
increase the electric-dipole response~\cite{Leon:2020p797, ercan:2023} and core electrons can 
partially screen charge noise at the 
interface~\cite{Barnes:2011, Higginbotham:2014}, making occupancy a 
site-specific post-fabrication knob that affects both the drive speed and coherence.

In this Article, we demonstrate that the confinement gates already present in a planar silicon MOS array are sufficient for coherent control of every qubit in the array. Using only the intrinsic SOC of the device, we electrically drive all four qubits of an array fabricated on an industrial 300-mm process with no micromagnet, no additional drive line, and no orbital degeneracy point tuning. We benchmark the resulting single-qubit gates at every site against a conventional on-chip antenna on the same device. Electrically driven gates reach fidelities of up to 99.53\%, measured via gate set tomography (GST)~\cite{Blumekohout:2013, Nielsen:2021}, comparable with those obtained using a dedicated on-chip antenna on the same device. We further show that electron occupancy acts as a post-fabrication knob for the drive efficiency: at one quantum dot site, increasing the dot occupancy from one to five electrons raises the Rabi frequency from \SI{0.14}{\mega\hertz} to \SI{1.03}{\mega\hertz}, at fixed input power, comparable to micromagnet-assisted EDSR. This speedup comes at the cost of shorter $T_1$ and $T_{2}^{\text{Hahn}}$. At other sites, the single-electron configuration remains optimal. Because electrical control requires no additional elements to the quantum processor unit cell, it is directly compatible with the dense, multilayer gate stacks of foundry-fabricated arrays and with the compact readout schemes recently demonstrated in the same platform~\cite{Laine:2026, Chittock-Wood:2026}.

\begin{figure}[t]
    \noindent\includegraphics[width=\columnwidth]{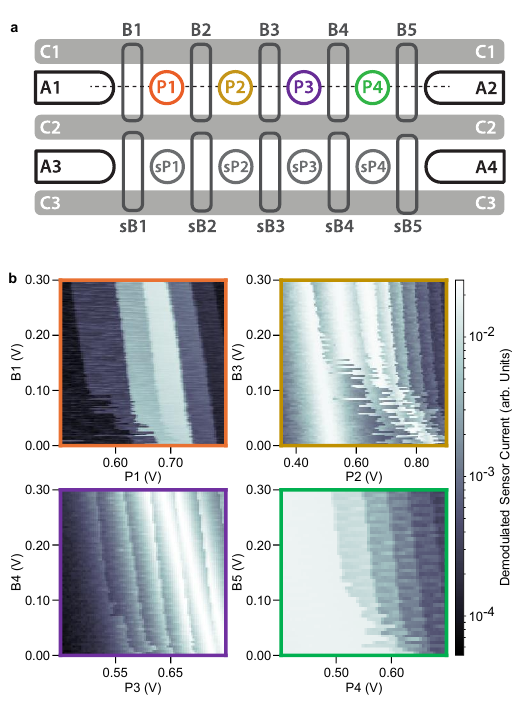}
    \caption{Overview of industrially fabricated $2 \times 4$ quantum dot array. \textbf{a} Schematic gate layout of the device. Electrons are accumulated beneath the ohmic accumulation gates \mbox{A1}--\mbox{A4} and confined beneath plunger gates \mbox{P1}--\mbox{P4} (upper row, colored borders) to form the quantum dots (circles). Barrier gates \mbox{B1}--\mbox{B5} and confinement gates \mbox{C1}--\mbox{C3} control tunnel coupling and lateral confinement. The lower row is tuned to form an SET beneath one of the sensor plunger gates, \mbox{sP1}--\mbox{sP4}. The SET acts as a single-shot charge sensor for the quantum dot directly above it (Methods). \textbf{b} Charge stability diagrams for sites \mbox{P1}--\mbox{P4} were measured and are used to determine the charge occupancy of each site and its corresponding voltage configuration.} 
    \label{fig:1}
\end{figure}

\begin{figure*}[t]
    \noindent\includegraphics[width=\textwidth]{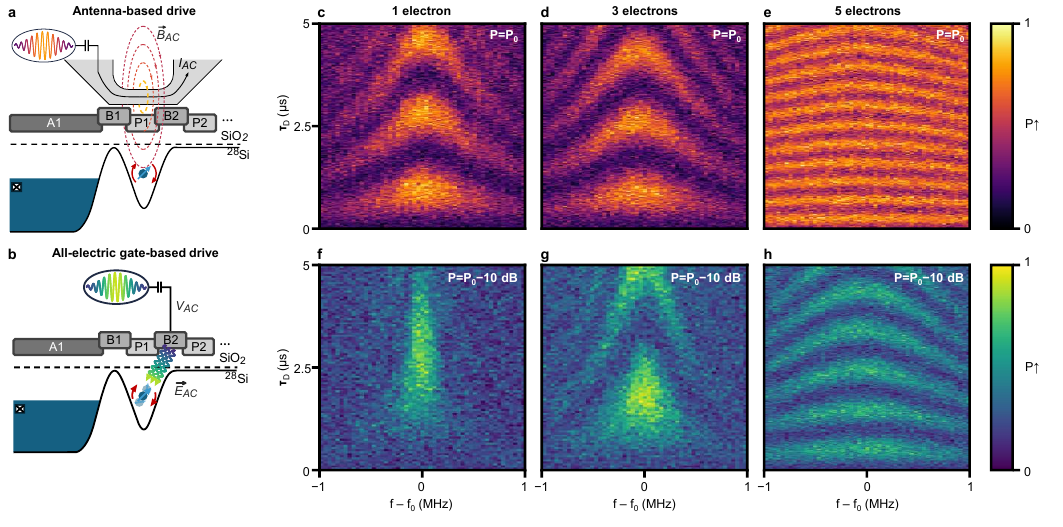}
    \caption{\textbf{Coherent spin control at site \mbox{P1} via antenna and gate drive in different electron occupancies.}
    \textbf{a,~b}, Schematics of the two drive modalities. In \textbf{a}, a microwave current produces a predominantly magnetic field $B_\mathrm{AC}$ at the dot. In \textbf{b}, a microwave voltage applied to the high-impedance gate \mbox{B2} produces an AC electric field $E_\mathrm{AC}$ that couples to the spin via intrinsic SOC.
    \textbf{c--e}, Antenna-driven Rabi oscillations in the 1-, 3- and 5-electron charge configurations, with input power $P = P_0$ delivered to the antenna.
    \textbf{f--h}, All-electrical gate-driven Rabi oscillations in the same charge configurations, with 10~dB less power delivered to the gate electrode.
    All panels in \textbf{c--h} are centered on the Larmor frequency $f_0$ of the respective charge configuration (Supplementary Table~S3 and Fig.~S4).}
    \label{fig:2}
\end{figure*}

\section*{QPU unit cell with all-electrical spin control}
We consider a quantum processor unit (QPU) based on a bilinear array of quantum dots~\cite{Ansaloni:2020, Chanrion:2020, Mohiyaddin:2021, Ansaloni:2023, Zhang:2024, Siegel:2024, HanLim:2025, Unseld:2025}, in which one row hosts the qubits and the adjacent row hosts the sensors. The device studied here is a $2\times4$ unit cell of this architecture (Fig.~\ref{fig:1}a) designed by Quantum Motion and fabricated by imec on a 300-mm wafer with an isotopically enriched $^{28}$Si epilayer (residual $^{29}$Si concentration \SI{800}{ppm}). The device was fabricated using a planar silicon MOS process with an overlapping gate design as described in refs~\cite{Stuyck:2021, Camenzind:2021, Elsayed:2024} (Methods). Each qubit is operated as a single quantum dot formed beneath one of the plunger gates, P$i$, of the upper row. Electrons are loaded into the quantum dots via tunneling through an adjacent barrier gate, B$j$, from an electron reservoir formed under either ohmic accumulation gate \mbox{A1} or \mbox{A2}. When operating quantum dots in sites \mbox{P2} and \mbox{P3}, the reservoir is extended through the intermediary plunger and barrier gates. 

Charge sensing is performed with a single-electron transistor (SET) formed under the sensor plunger gate, sP$i$, directly below the qubit. The sensor detects spin-dependent tunnelling of electrons from P$i$ to the reservoir (Methods), acting as a single-shot readout device for the qubit above it~\cite{Elzerman:2004p431, Morello:2010}. The electron occupancy of each dot is set by the plunger and barrier voltages and assigned by counting charge transitions from the fully depleted dot in the charge stability diagrams of Fig.~\ref{fig:1}b. We operate at odd occupancies of one-, three-, and five- electrons, for which the filled core shells are expected to leave a single unpaired valence spin that behaves as a spin-1/2 qubit. Throughout, ``valence'' refers to the electron addressed and ``core'' to the remaining electrons.


Measurements are performed at the base temperature of a dilution refrigerator ($T \sim9$~mK; electron temperature $T_\mathrm{e} = 130$~mK). An in-plane magnetic field \mbox{$B_0 = 620$~mT} is applied along the [110] crystal direction, parallel to the axis of the array, corresponding to Larmor frequencies between roughly 17.36-17.38~GHz. This orientation is expected to maximize the Dresselhaus contribution to the interface SOC, which varies as $\sin 2\phi_B$ with the angle $\phi_B$ of the field from [100]~\cite{Jock:2018, Tanttu:2019, Ferdous:2018p26, Chittock-Wood:2026}. As discussed below, the same choice maximizes the sensitivity of the qubit frequency to electrical noise. Spin rotations are driven in two ways. An on-chip antenna, designed to deliver a predominantly magnetic microwave field, provides conventional ESR. A microwave tone applied to a high impedance gate (B$i$, P$i$, or C$i$) through a cryogenic bias tee on the sample printed circuit board provides EDSR. The two lines are nearly identical, differing only in that the antenna's wiring has \SI{10}{dB} less attenuation than the gates' wiring (Methods). Having both drives available on the same device allows them to be compared on the same qubit, in the same charge state, under otherwise identical conditions. To determine the optimal drive gate for each site, we map out Rabi frequency as a function of gate and choose the gate with the fastest response, as shown for site P1 in Supplementary Section~S7.

\section*{Occupancy-enhanced electric-dipole spin resonance}
Having established the two drive modalities, we first compare them as a function of electron occupancy in site \mbox{P1}. Figure~\ref{fig:2}c--e shows antenna-driven Rabi oscillations at site \mbox{P1} with 1-, 3- and 5-electrons, and Fig.~\ref{fig:2}f--h shows electrically driven oscillations for the same charge occupancies. In both cases, the Rabi frequency increases with occupancy: slightly between one and three electrons, and markedly between three and five. With antenna drive, the $\pi/2$ time $T_{\pi/2}$ decreases 
from \SI{462.9}{\nano\second} to \SI{431.0}{\nano\second} 
and then \SI{118.5}{\nano\second}, corresponding to Rabi 
frequencies $f_\mathrm{Rabi} = \SI{0.54}{\mega\hertz}$, 
\SI{0.58}{\mega\hertz} and \SI{2.11}{\mega\hertz}, a factor 
of 3.9 increase. With electrical drive, $T_{\pi/2}$ decreases from \SI{1.77}{\mu\second} to \SI{945.2}{\nano\second} and \SI{242.3}{\nano\second}, corresponding to \SI{0.14}{}, \SI{0.26}{} and \SI{1.03}{\mega\hertz}, a factor of 7.3 increase obtained by changing only the static DC\ gate voltages. The all-electrical drive values are obtained with \SI{10}{dB} less power delivered to the device than the antenna-driven values; correcting for the corresponding factor of 3.2 in amplitude gives \SI{0.45}{}, \SI{0.84}{} and \SI{3.3}{\mega\hertz}, so gate drive is comparable to antenna drive for one electron and more efficient for three and five. The five-electron Rabi frequency of \SI{1.03}{\mega\hertz} approaches control speeds obtained using micromagnet-assisted EDSR in Si/SiGe~\cite{Kawakami:2014, Yoneda:2018} and intrinsic EDSR at an orbital-degeneracy point in Si-MOS~\cite{Gilbert:2023}, without the fabrication overhead of the former or the tuning overhead of the latter (Supplementary Section~S8).

We highlight that the occupancy dependence under antenna drive is itself informative. A purely magnetic drive should give a Rabi frequency independent of occupancy, up to the percent-level variation in $g$-factor between charge states. The factor of 3.9 increase we observe between one and five electrons therefore indicates that the antenna drive is not purely magnetic: the antenna also produces a finite AC electric field at the dot that drives orbital motion of the valence electron. The antenna response is therefore an admixture of ESR and EDSR~\cite{Dehollain:2013, Gilbert:2023}, whose electric component grows with occupancy for site \mbox{P1}. 

\begin{figure*}[t]
    \noindent\includegraphics[width=\textwidth]{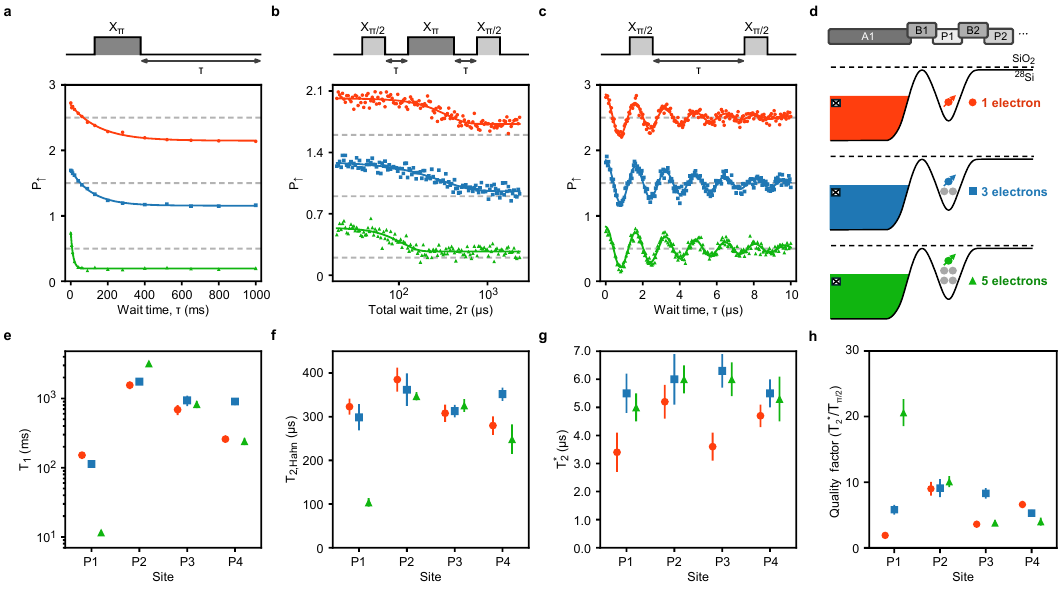}
    \caption{\textbf{Spin relaxation and coherence across electron occupancies.}
    \textbf{a--c}, Coherence measurement pulse sequences and data at site \mbox{P1}.
    \textbf{a}, Spin relaxation measurements showing spin-up probability as a function of wait time $\tau$.
    \textbf{b}, Hahn-echo measurements showing spin coherence as a function of total wait time $2\tau$, on a logarithmic scale.
    \textbf{c}, Ramsey oscillations as a function of wait time $\tau$.
    Data for the 1- (red circles), 3- (blue squares) and 5-electron (green triangles) occupancies are vertically offset for clarity. $T_{1}$, $T_{2}^{\text{Hahn}}$ and $T_{2}^{*}$ are extracted from fits (solid lines) to the experimental data (markers); see Methods.
    \textbf{d}, Cross-section schematics of the single quantum dot at site \mbox{P1}, with color-coded charge configurations and the corresponding marker symbols.
    \textbf{e--g}, $T_{1}$, $T_{2}^{\text{Hahn}}$ and $T_{2}^{*}$ across all four sites. \textbf{h}, Quality factor ($T_{2}^{*}/T_{\pi/2}$) across sites \mbox{P1}--\mbox{P4}. In \textbf{e--h}, symbol color and shape denote electron occupancy as in \textbf{a--d}, points at each site are offset horizontally for clarity, and error bars are $1\sigma$ fit uncertainties; where not visible, they are smaller than the symbol size.}
    \label{fig:3}
\end{figure*}

We note that the enhancement at \mbox{P1} is not universal. Repeating the occupancy sweep at the other sites, we find that the electrically driven Rabi frequency changes by factors of 0.6 and 0.5 between one and five electrons at \mbox{P3} and \mbox{P4} (Supplementary Figure~S3). At \mbox{P2}, it is unchanged within error. This site dependence is expected, since whether the five-electron valence orbital acquires a larger dipole response depends on the orbital and valley spectrum of that particular dot, which is set by its local confinement and interface structure~\cite{Ferdous:2018p26, Cifuentes:2024}. Occupancy therefore does not enhance intrinsic EDSR uniformly; rather, it is a site-specific tuning parameter, and the relevant question is whether, at each site, an occupancy exists at which the balance between speed and coherence is favorable. We address this in the following sections, using \mbox{P1} as the detailed case and reporting the best-occupancy result at every site.

Several mechanisms can contribute to the enhancement of SOC-mediated Rabi frequency with occupancy, and they are not mutually exclusive. First, the valence electron of a five-electron dot occupies an excited orbital that is more extended than the ground orbital. A more extended orbital is displaced further by a given AC gate voltage, and the SOC-mediated Rabi frequency scales with dot size~\cite{Golovach:2006p165319, Rashba:2008p195302}; it also samples a larger area of the interface, where steps and alloy disorder modulate the local Dresselhaus and Rashba terms. Second, the valence orbital is hybridized with nearby valley and orbital excited states, which is known to enhance the effective SOC~\cite{Huang:2017, Corna:2018, Jock:2022, Gilbert:2023, Willmes:2026}. Third, Coulomb repulsion from the core electrons softens the confinement seen by the valence electron, further increasing its electric-dipole response~\cite{Leon:2021, ercan:2023}, consistent with larger DC Stark shift at higher occupancy (Supplementary Section~S9). Distinguishing these contributions requires the Rabi frequency as a function of magnetic-field orientation, together with the valley and orbital splittings in each charge state. We performed preliminary excited state spectroscopy (Supplementary Section~S6), but leave a full analysis to future work.

\section*{Coherence in the multielectron regime}

The enhanced SOC that makes the spin easier to drive electrically also exposes it to electrical noise, so the faster control obtained at higher occupancy must be weighed against faster decoherence. To quantify this trade-off, we measure spin-relaxation time $T_1$, the Hahn-echo coherence time $T_{2}^{\text{Hahn}}$, and the inhomogeneous dephasing time $T_2^*$ at site \mbox{P1} for each occupancy (Fig.~\ref{fig:3}a--c). We repeat these measurements at every site of the array (Fig.~\ref{fig:3}d--f). The results for \mbox{P1} are summarized in Table~\ref{tab:coherence}.

\begin{table*}[t]
\centering
\caption{\textbf{Gate and coherence times at site \mbox{P1}.} Coherence times are calculated from the fits in Fig.~\ref{fig:3}a--c; $T_{\pi/2}$ is the calibrated electrically driven $\pi/2$ time. The right-hand columns give the number of $\pi/2$ rotations that fit within $T_2^*$ and $T_{2}^{\text{Hahn}}$, with uncertainties propagated from the coherence-time fits. The full array data for \mbox{P1}--\mbox{P4} is summarized in Supplementary Table~S2.}
\label{tab:coherence}
\begin{tabular}{l c c c c c c}
\toprule
 & $T_{\pi/2}$ & $T_1$ & $T_2^*$ & $T_{2}^{\text{Hahn}}$ & $T_2^*/T_{\pi/2}$ & $T_{2}^{\text{Hahn}}/T_{\pi/2}$ \\
 & (ns) & (ms) & ($\mu$s) & ($\mu$s) & & \\
\midrule
$1e^-$ & 1770.8 & $152 \pm 14$   & $3.4 \pm 0.7$ & $323 \pm 18$ & $1.9 \pm 0.4$ & $182 \pm 10$ \\
$3e^-$ & 945.2  & $113 \pm 5$    & $5.5 \pm 0.7$ & $299 \pm 30$ & $5.8 \pm 0.7$ & $316 \pm 32$ \\
$5e^-$ & 242.3  & $11.6 \pm 0.8$ & $5.0 \pm 0.5$ & $104 \pm 10$ & $21 \pm 2$    & $429 \pm 41$ \\
\bottomrule
\end{tabular}
\end{table*}

At \mbox{P1}, both $T_1$ and $T_{2}^{\text{Hahn}}$ decrease with occupancy. $T_1$ decreases from \SI{152}{\milli\second} to \SI{11.6}{\milli\second} and $T_{2}^{\text{Hahn}}$ from \SI{323}{\micro\second} to \SI{104}{\micro\second} between one and five electrons. These trends are consistent with the enhanced SOC inferred from the Rabi measurements: a larger spin--charge admixture increases phonon-mediated relaxation through spin--valley or spin--orbit mixing~\cite{Yang:2013p2069, Huang:2014p235315}, and makes the qubit frequency more sensitive to high-frequency charge noise, which sets the coherence time~\cite{Huang:2014p195302}. We note, however, that the Rabi frequency increases faster than the decoherence rate: the number of $\pi/2$ rotations per $T_{2}^*$, or the quality factor, more than doubles from one to five electrons. By this metric relevant for computation, the five-electron dot at \mbox{P1} should offer higher control fidelities as seen in Table~\ref{tab:coherence}, providing a deliberate way to define what the best occupancy is for each site.

The inhomogeneous dephasing time shows the opposite trend. At \mbox{P1}, $T_2^*$ increases from $\SI{3.4}{\micro\second}$ with one electron to \SI{5.5}{\micro\second} and \SI{5.0}{\micro\second} with three and five electrons, indicating that the quasistatic noise acting on the valence spin is partially suppressed at higher occupancy; together with the faster gates, the number of rotations per $T_2^*$ increases by more than an order of magnitude. A similar improvement is observed at \mbox{P3}, whereas \mbox{P2} and \mbox{P4} show no clear occupancy dependence within error (Fig.~\ref{fig:3}f). We note that the absolute values of $T_2^*$ measured here are short compared with those reported for other isotopically enriched MOS devices ~\cite{Veldhorst:2014, Steinacker:2025}. With a residual $^{29}$Si concentration of \SI{800}{ppm}, the hyperfine contribution to dephasing should be negligible on this scale, so the dephasing in the present device is likely dominated by charge noise coupling to the qubit frequency through the spin--orbit-induced Stark shift. Indeed, the interface SOC that makes these sites electrically controlled also makes their Larmor frequency sensitive to slow charge fluctuations. Both effects are maximized for the [110] external field orientation used here~\cite{Jock:2018, Tanttu:2019}. In this picture, the marginal improvement in $T_2^*$ with occupancy at \mbox{P1} and \mbox{P3} can plausibly arise from screening of the slow charge fluctuations at the Si/SiO$_2$ interface by the core electrons~\cite{Barnes:2011, Ercan:2022p247701}.


Across the array, $T_1$ spans more than an order of magnitude between sites: \mbox{P1} has a $T_1$ of \SIrange{100}{150}{\milli\second} at low occupancy, whereas \mbox{P2} and \mbox{P3} show $T_1 \ge 500$~ms at every occupancy (Fig.~\ref{fig:3}d). Together with the site-dependent Rabi enhancement, this variability illustrates why a post-fabrication tuning parameter is valuable: in an array whose interface disorder differs from dot to dot, neither the drive strength nor the coherence of a given site can be assumed in advance, and the charge configuration allows speed to be traded against coherence at each site after the device is made.

\begin{figure}[t]
    \includegraphics[width=88mm]{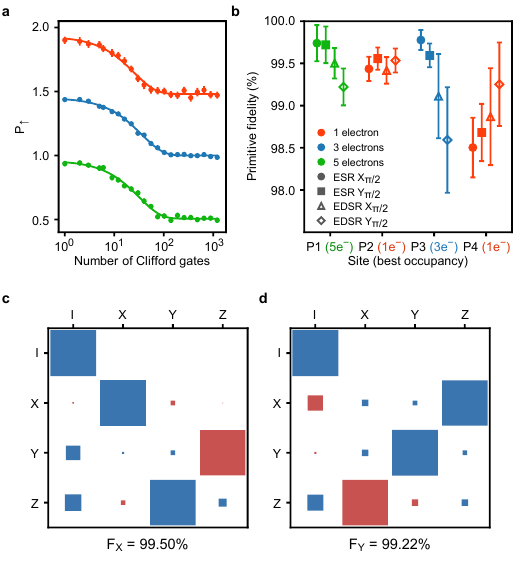}
    \caption{Single-qubit randomized benchmarking and gate-set tomography. \textbf{a} Electrically driven randomized benchmarking in site \mbox{P1} for the 1-, 3-, and 5-electron occupancies. The spin-up probability is shown as a function of the number of Clifford gates. Traces are offset vertically for clarity; the displayed spin-up probability for each dataset is $P_{\uparrow}^{\mathrm{plot}} = s\,P_{\uparrow}^{\mathrm{meas}} + c$, with $(s,\,c) = (4.33,\,-0.60)$, $(1.62,\,+0.15)$, and $(2.79,\,-0.46)$ for the 1-, 3-, and 5-electron datasets respectively. All reported fidelities are extracted from fits to the unscaled, unshifted data (Methods). Lines are fits to the standard RB decay model. \textbf{b} GST average gate fidelities across sites \mbox{P1}--\mbox{P4} for both antenna (ESR) and gate drives (EDSR). Data are reported for the best-performing occupancy of a site, as defined in Table~\ref{tab:coherence} and Supplementary Table~S2. Error bars denote 95\% confidence intervals from pyGSTi's Hessian-based confidence regions on the gauge-invariant estimate. \textbf{c,d} Process matrices of the $X_{\pi/2}$ and $Y_{\pi/2}$ gates, respectively, from GST in the 5-electron regime, with corresponding gate fidelities $F_X$ and $F_Y$. The area of each square is proportional to the magnitude of the matrix element and its color gives the sign (blue, positive; red, negative).} 
    \label{fig:4}
\end{figure}

\section*{Single-qubit Benchmarking}
Having characterized the speed and coherence of the qubit at each occupancy, we now assess the fidelity of the resulting gates. We first perform randomized benchmarking~(RB)~\cite{Knill:2008, Magesan:2011} with electrically driven gates at site P1 (Fig.~\ref{fig:4}a). The average Clifford fidelity increases from 95.80\,\% with one electron to 98.51\,\% with three and 98.50\,\% with five, corresponding to primitive-gate fidelities of 97.76\,\%, 99.21\,\%, and 99.20\,\% respectively. The ordering follows the quality factor in Table~\ref{tab:coherence}. The estimated decoherence incurred per gate which is approximately $T_{\pi/2}/T_{2}^{\text{Hahn}}$, decreases from $\sim5.5\times10^{-3}$ to $\sim2.3\times10^{-3}$ between one and five electrons, and the longer $T_2^*$ at higher occupancy further reduces the quasistatic detuning error of each primitive gate. Thus, at this site (\mbox{P1}), the multielectron regime yields better gate fidelities despite its shorter $T_1$ and $T_{2}^{\text{Hahn}}$.

To further characterize individual gates, we perform gate set tomography (GST)~\cite{Blumekohout:2013, Nielsen:2021} on the $\{I, X_{\pi/2}, Y_{\pi/2}\}$ gate set (Fig.~\ref{fig:4}c,d). With five electrons, GST returns average gate fidelities of \SI{99.50}{\percent} for $X_{\pi/2}$ and \SI{99.22}{\percent} for $Y_{\pi/2}$, in agreement with RB, compared to \SI{96.09}{\percent} and \SI{95.74}{\percent} with one electron. Decomposing the reconstructed error generators into Hamiltonian and stochastic components reveals that the infidelity is dominated by stochastic errors, with coherent over-rotation and axis errors accounting for less than 0.0049\% of the total infidelity. The gate errors are therefore predominantly incoherent, arising from decoherence during the gate or from fluctuations of the qubit frequency rather than from miscalibration.

One contribution to these fluctuations that we can identify directly is a drift of either microwave power or Larmor frequency during extended sequences of gate operations (Supplementary Section~S10). Drive-induced frequency shifts of this kind have been attributed to local heating by control pulses~\cite{Takeda:2018} and can be corrected using pre-heating pulses or operating the cryostat at elevated temperatures ~\cite{Philips:2022, Takeda:2022, Watson:2018}. In the present work, we are unable to operate at higher temperatures owing to a reduction in measurement visibility when performing Elzerman spin readout\cite{Elzerman:2004p431, Keith:2019}. Whether this drift or the intrinsic dephasing discussed above is the dominant source of error cannot be separated with the present data. To approach the >$99.9\%$ fidelities demonstrated with micromagnet-based devices~\cite{Yoneda:2018}, the natural strategies include operating at higher temperatures (utilizing Pauli spin blockade [PSB] readout) or incorporating real-time frequency tracking during long sequences.

Finally, we benchmark all four sites under both drives in the occupancy that optimizes the quality factor (Fig.~\ref{fig:4}b). This best occupancy differs between sites, five electrons at \mbox{P1}, three at \mbox{P3} and one at \mbox{P2} and \mbox{P4}, as expected from the site-dependent quality factor enhancement and the variation in $T_1$ described above. When filling the dot does not improve the drive efficiency, but only costs coherence, the single-electron configuration is preferred. For \mbox{P2}, quality factors across occupancies are consistent within experimental error. At every site, electrically driven $X_{\pi/2}$ and $Y_{\pi/2}$ gates reach fidelities within $\sim0.5$\% of those obtained with the dedicated antenna, despite a 10 dB difference in input power. The highest electrical gate fidelity of 99.53\% is achieved in site \mbox{P2}.  All-electrical control via intrinsic SOC, using only the gate electrodes already present in the QPU, therefore performs well compared to dedicated ESR drive lines incorporated in the array.

\section*{Conclusions}

We have shown that the confinement gates of a planar silicon MOS array are
sufficient for coherent single-qubit control. Using the intrinsic SOC of the
silicon interface, we have driven every site of a four-qubit array fabricated
on an industrial 300-mm process without a micromagnet, a dedicated microwave
line, or tuning to an orbital-degeneracy point (Supplementary Section~S8), reaching fidelities comparable
with those of a conventional on-chip antenna. A key motivation for
replacing magnetic with electrical drive is field confinement: unlike microwave
magnetic fields, which extend over a wavelength and are difficult to restrict
to a single site, AC electric fields decay on the scale of the gate pitch.

We find no evidence that the observed spin rotations arise from parasitic
leakage into the on-chip ESR antenna or neighboring gate electrodes, as
transmission measurements across all gate-electrode and antenna-line pairs
show no correlation between inter-line coupling and Rabi frequency
(Supplementary Section~S2). Further, the occupancy enhancement of the Rabi
frequency is independent of which gate electrode provides the drive
(Supplementary Section~S7), suggesting it reflects a property of the dot
rather than the drive geometry. Site selectivity is reinforced spectrally:
at fixed external field, the Larmor frequencies of the four sites differ by
2--12\,MHz, several times the 0.5--2\,MHz Rabi frequencies employed, so a
tone resonant with one qubit is off-resonant with its neighbors by many
linewidths (Supplementary Section~S4).

Beyond addressability, the electron occupancy of each dot provides a
post-fabrication tuning parameter for the drive itself. Its effect is
site-specific, as expected for an interface-induced coupling: at one site,
filling the dot to five electrons increases the electrically driven Rabi
frequency by nearly an order of magnitude and suppresses quasistatic
dephasing, such that the number of gates per coherence time increases and
the single-qubit fidelity improves despite shorter $T_1$ and
$T_{2}^{\text{Hahn}}$. At other sites, the single-electron configuration
remains optimal. Electron occupancy is therefore a valuable site-specific
calibration knob rather than a global design choice. The residual gate
infidelity is predominantly incoherent, with contributions from dephasing
and drive-induced drift of the Larmor frequency; both are expected to
improve with real-time frequency feedback and with the lower drive amplitudes
that the multielectron regime permits.

Removing both the micromagnet and the antenna from the unit cell simplifies
the process flow and releases routing resources, an advantage that grows with
array density in the multilayer gate stacks of foundry-fabricated
processors~\cite{Zwerver:2022p184, Neyens:2024p80}. In the bilinear
architecture considered here, every control signal can be delivered through
the same gate layers that define the dots. Together with recent demonstrations
of compact readout~\cite{Laine:2026, Chittock-Wood:2026} and of $>99\%$
two-qubit fidelities in industrially fabricated MOS unit
cells~\cite{Steinacker:2025}, these results support a path to large-scale
spin-qubit processors in which readout, control, and qubit definition are all
performed using a single shared gate layer.

\section*{Methods}

\subsection*{Device fabrication}
The device is a $2\times4$ quantum dot array designed by Quantum Motion and fabricated by imec on a 300-mm wafer in an overlapping-gate planar MOS patterning process~\cite{Stuyck:2021, Elsayed:2024, Camenzind:2021}. The wafer contains an isotopically enriched $^{28}$Si epilayer with a residual $^{29}$Si concentration of \SI{800}{ppm}. The gate layers are made of polycrystalline silicon and are electrically isolated  from one another with a high-temperature-deposited SiO$_2$ layer ~\cite{Stuyck:2021}. The gate layout is shown schematically in Fig.~1a: in each adjacent row, plunger gates (\mbox{P1}--\mbox{P4}) alternate with barrier gates (\mbox{B1}--\mbox{B5}), confinement gates (\mbox{C1}--\mbox{C3}) run in the transverse direction, and accumulation gates (\mbox{A1}--\mbox{A4}) on top of Ohmic implanted regions terminate each row at source and drain. We choose to operate the array with the upper row hosting the qubits and the lower row hosting the charge sensors. The on-chip antenna is fabricated on a layer directly above the array.


\subsection*{Experimental set-up}
The device is cooled in a Bluefors LD250 dilution refrigerator to a base temperature of $\sim$\SI{9}{\milli\kelvin}. DC bias voltages are generated by homebuilt DACs and passed through a series of room temperature voltage dividers (2:1 division) and a bank of low-pass filters. There is an additional stage of low-pass filters at cryogenic temperatures as outlined in Supplementary Figure~S1. The electron temperature is measured to be $T_\mathrm{e}\approx\SI{130}{\milli\kelvin}$. Microwaves are generated by a Rohde \& Schwarz SGS100A frequency extended to 20 GHz using an SGU100A. The source is I/Q modulated using a Zurich Instruments HDAWG. The RF source and AWG are both referenced to a FS725 Rubidium Frequency Standard. The input microwave signal is amplified at room temperature using a ZVE-3W-183+ (35 dB gain), gated by a PIN-diode switch, and band-pass filtered by a cavity filter (16.45--17.45~GHz). The signal is delivered to the device through attenuated coaxial lines (Supplementary Figure~S1). When applied to a gate electrode, the microwaves are combined with the DC gate voltages through on-PCB bias tees. Charge-sensor current is amplified by two-stage cryogenic HEMT amplifiers and then demodulated with a Zurich Instruments MFLI lock-in amplifier. The antenna line carries \SI{10}{dB} less cryogenic attenuation than the gate lines; this difference is used in the main text when comparing antenna and gate drive at equal source power.

\subsection*{Charge-state assignment and spin readout}
Single quantum dot electron occupancy was assigned from charge stability diagrams by counting 
charge transitions from the zero occupancy regime. Sites \mbox{P1}--\mbox{P4} were 
operated at odd occupancies $N = 1-$, $3-,$ and $5-$ electrons~\cite{Hu:2001,Leon:2020p797}. Spin 
readout used energy selective spin-to-charge conversion~\cite{Elzerman:2004p431,Morello:2010}: 
the plunger gate was pulsed to the $N \leftrightarrow (N-1)$ charge 
transition and the resulting SET demodulated current was integrated over a 15
ms window, with a measurement bandwidth of 10 kHz; spin-up events were identified by a threshold on the 
time-averaged sensor signal. 

The spin qubit manipulation is performed as follows:

\begin{enumerate}[label=(\arabic*), leftmargin=2em]

  \item \textbf{Empty}: "Empty" the single quantum dot by biasing the gate voltages such that
        the ground state is in the 0-electron (or 2- or 4-) charge occupancy, over a duration
        of \SI{2}{\milli\second}.

  \item \textbf{Load}: Load the ground state, spin down, electron configuration for the given occupation via pulsing to the charge transition voltage of the desired occupancy and waiting for a duration of 
        \SI{15}{\milli\second}, set by the dot-to-reservoir tunnel rate.

  \item \textbf{Control}: Wait for a pre-control delay of \SI{100}{\micro\second} to allow for unblanking of the microwave switch and then apply control microwave signals for a time of up to 
        \SI{5}{\milli\second}.

  \item \textbf{Read}: Wait for a pre-measure delay of \SI{50}{\micro\second}, before
        integrating the SET current, for a measurement time of \SI{15}{\milli\second}.

\end{enumerate}

\subsection*{Coherence measurements}
All coherence measurements use the empty--load--control--read cycle described above, with the pulse sequence applied during the control stage. Fits use least-squares minimization, and the uncertainties shown in Fig.~3 are $1\sigma$ values from the fit covariance matrix.

The spin relaxation time $T_1$ is measured by applying an $X_\pi$ pulse to the loaded spin-down state and waiting a time $\tau$ at the control point before readout. $\tau$ is logarithmically spaced with 500 shots per point. The decay is fitted to $P_\uparrow = A\,e^{-\tau/T_1} + B$.

The Hahn-echo coherence time $T_2^{\mathrm{Hahn}}$ is measured with the sequence $X_{\pi/2}$--$\tau$--$Y_\pi$--$\tau$--$X_{\pi/2}$. Each point comprises 50 shots, taken as 10 consecutive repetitions in each of 5 sweeps. The decay is fitted to the stretched exponential $P_\uparrow = A\,e^{-(2\tau/T_2^{\mathrm{Hahn}})^{\alpha}} + B$, with the stretch exponent $\alpha$ left free.

The dephasing time $T_2^{*}$ is measured with the Ramsey sequence $X_{\pi/2}$--$\tau$--$X_{\pi/2}$, with the microwave drive detuned by 0.25 to \SI{1}{\mega\hertz} from the qubit frequency $f_0$. Each point comprises 80 shots (40 repetitions in each of 2 sweeps). The fringes are fitted to $P_\uparrow = A\,e^{-\tau/T_2^{*}}\cos(2\pi f_{\mathrm{R}}\tau + \phi) + B$, where the fringe frequency $f_{\mathrm{R}}$ is a free parameter. The quality factor in Fig.~3h is $T_2^{*}/T_{\pi/2}$, where $T_{\pi/2}$ is the calibrated $X_{\pi/2}$ pulse duration.

\subsection*{Randomized benchmarking}

Single-qubit randomized benchmarking~\cite{Knill:2008,Magesan:2011}
uses the 24-element Clifford group decomposed into
$\{I, X_{\pi/2}, Y_{\pi/2}, X_{\pi}, Y_{\pi}\}$ primitives.
For each sequence length $m$, we measure random sequences
of $m-1$ Cliffords followed by the unique inverting element
with 100 shots each.
The sequence-averaged return probability is fitted to
$Ap^{m}+c$.
The corresponding primitive-gate fidelity is obtained from
the per-Clifford depolarizing parameter $p$ using
$F_{\mathrm{prim}} = 1-(1-F_{\mathrm{Clifford}})/\langle r\rangle$,
where $\langle r\rangle = 1.875$.
For display in Fig.~4a, each decay curve is transformed as
$P_{\uparrow}^{\mathrm{plot}} = s\,P_{\uparrow}^{\mathrm{meas}} + c$,
with $(s,\,c) = (4.33,\,-0.60)$, $(1.62,\,+0.15)$, and
$(2.79,\,-0.46)$ for the 1-, 3-, and 5-electron datasets
respectively, to stack the curves for visual comparison.
This affine transformation preserves the decay constant $p$:
since $s(Ap^{m}+B)+c = (sA)p^{m}+(sB+c)$, the fidelity
$F=(1+p)/2$ is identical whether extracted from the raw
or the rescaled data.
The scale factors reflect differences in readout and
initialization contrast between charge configurations,
which arise from the occupancy-dependent tunnel rate
to the reservoir.

\subsection*{Gate-set tomography}

GST~\cite{Blumekohout:2013, Nielsen:2021} is performed on $\{I, X_{\pi/2}, Y_{\pi/2}\}$ using \textsc{pyGSTi} (version 0.9.14.3) with a maximum sequence depth $L_\mathrm{max} = 64$ and 100 shots per circuit. Gate fidelities are computed from gauge-invariant error metrics calculated by GST using the full trace-preserving model. Error-generator decomposition into Hamiltonian and stochastic components follows Refs.~\cite{Blumekohout:2013, Nielsen:2021}.

\section*{Data availability}
The data that support the findings of this study are available from the corresponding author upon reasonable request. The data are part of an active research program on this device, and they are not deposited in a public repository in order to avoid their misappropriation, including their scraping for the training of artificial-intelligence models, before the program is complete.

\section*{Code availability}
The code used for data acquisition and analysis is available from the corresponding author upon reasonable request.

\section*{Acknowledgements}
We acknowledge helpful conversations with A. J. Fisher at Quantum Motion. The team at Penn also acknowledges indirect support from the ARO (grant W911NF-23-1-0242), and the AFOSR (grants FA9550-25-1-0143 and FA9550-26-1-B285).  V. K. B. acknowledges support from NSF GRFP (DGE-2236662). M.F.G.-Z. acknowledges support from the European Union under the European Research Council (ERC) Consolidator Grant agreement No. 101230992 and the UKRI Future Leaders Fellowship (MR/V023284/1).

\section*{Author contributions}
N.D.J. and V.K.B. performed the measurements with contributions from S.W.O., S.C., M.P., and J.M.H. N.D.J. and V.K.B. analyzed the data. N.D.J., V.K.B., A.J.S. and R.C.C.L. interpreted the results. G.A.O., D.J.I., K.M. and A.C. designed the QPU. S.K., J.J., Y.S., D.W., S.B., led by K.d.G., developed the 300-mm
silicon MOS process and fabricated the device. J.J.L.M., M.F.G.-Z, and A.J.S. supervised the project. N.D.J., V.K.B. and A.J.S. wrote the manuscript with input from all authors.

\section*{Competing interests}
The authors declare no competing interests.

\beginsupplement

\newpage

\bibliographystyle{apsrev4-2}
\bibliography{bibliography}

\end{document}